\pdfoutput=1

\documentclass[letterpaper,twocolumn,10pt]{article}
\usepackage{usenix2019_v3}

\usepackage{amsmath,amssymb,amsthm}
\usepackage{graphicx}
\usepackage{booktabs}
\usepackage{tabularx}
\usepackage{multirow}
\usepackage{colortbl}
\usepackage{array}
\usepackage{subcaption}
\usepackage{listings}
\usepackage{algorithm}
\usepackage{algorithmic}
\usepackage{xspace}

\graphicspath{{photo/}}

\newcommand{\sys}{our framework\xspace}
\newcommand{\Sys}{Our framework\xspace}

\begin{document}

\date{}

\title{\Large \bf Continuous Formal Verification of Control Planes \\ in Reinforcement Learning Systems}

\author{
{\rm Zhenyuan Zhou$^{1}$\quad Ao Zhou$^{1}$\quad Tong Qiao$^{1}$\quad Lingkun Long$^{1}$\quad Yang Su$^{1}$\quad Yunuo Xia$^{1}$}\\[2pt]
{\rm Maocheng Zuo$^{1}$\quad Hao Lin$^{2}$\quad Chao Yu$^{3}$\quad Chunming Hu$^{1}$\quad Jianlei Yang$^{1,*}$}\\[5pt]
{\normalsize\itshape $^{1}$Beihang University\qquad $^{2}$Infinigence AI\qquad $^{3}$Tsinghua University}\\[3pt]
{\footnotesize\normalfont\ttfamily \{zyzhou, aozhou, by2006149, longxmas, buaayangsu, zy2606326, zmc0122, hucm, jianlei\}@buaa.edu.cn}\\[-1pt]
{\footnotesize\normalfont\ttfamily linhaomails@gmail.com\qquad zoeyuchao@gmail.com}\\[2pt]
{\footnotesize\normalfont $^{*}$Corresponding author.}
}

\maketitle

\begin{abstract}
Reinforcement learning (RL) systems coordinate training, inference, and environment workers through a control plane, while the data plane executes backend operations such as computation and communication.
However, mainstream RL systems couple control-plane logic tightly with the data plane, so rapid feature additions and coding agent edits easily introduce bugs that are difficult to verify.
In this paper, we present a framework for building verifiable control planes in evolving RL systems.
From one declarative specification, \sys derives concurrency constraints and translates it into an executable control plane and an aligned Lean~4 formal model.
Its verifier prevents proof timeouts through static error detection, invariant synthesis, and modular decomposition, while an independent auditor validates untrusted proofs against frozen models, exact theorem signatures, and standard axioms.
The verified control plane binds to the unmodified data plane through typed interfaces with hardware-aware scheduling and runtime guards.
Evaluated on verl, slime, and RLinf, \sys covers 88.4\%--92.9\% of historical control-plane issues and 92.5\%--96.1\% of fix pull requests, uncovering 103 unreported bugs with all 38 RLinf bugs confirmed upstream.
On passed evolution tasks, coding agents reuse 93.8\%--98.5\% of audited proofs, while verified scheduling and runtime guards adapt across GPUs, eliminate tested violations, and keep control-plane overhead below 0.001\% of step latency.
\end{abstract}
\section{Introduction}
\label{sec:intro}

\begin{figure}[t]
  \centering
  \includegraphics[width=\linewidth]{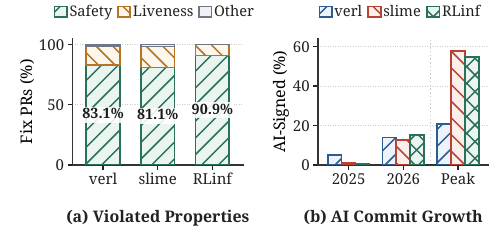}
  \vspace{-1.1em}
  \caption{Violated properties across 458 control-plane fix PRs in (a) and annual and peak monthly AI-signed commit shares across 5369 commits in (b) for verl~\texttt{v0.9.1}, slime~\texttt{v0.4.0}, and RLinf~\texttt{v0.4}.}
  \label{fig:motivation}
  \vspace{-0.7em}
\end{figure}

Reinforcement learning (RL) systems such as verl~\cite{hybridflow25}, slime~\cite{slime25}, and RLinf~\cite{rlinf26} post-train large language and embodied models by coordinating heterogeneous workers across shared GPU clusters, including actors, rollout engines, critics, reward models, simulators, and robot interfaces.
While the data plane executes tensor computation, collective communication, and simulation across steps, the control plane manages device residency, weight and key-value (KV) cache consistency, concurrency across workers, and recovery on failure.
However, mainstream RL systems couple control-plane logic tightly with training loops, resource managers, and worker modules, making coordination difficult to review and verify.
Across all 3699 issues and 8258 pull requests (PRs) through verl~\texttt{v0.9.1}, slime~\texttt{v0.4.0}, and RLinf~\texttt{v0.4}, control-plane changes account for 24.2\%--30.9\% of PRs excluding documentation and maintenance.
Moreover, 62.2\%--76.0\% of control-plane PRs span multiple shared objects, and 46.5\%--58.4\% of fixes address silent errors, hangs, or out-of-memory (OOM) failures.
At the same time, control-plane logic forms a compact discrete state machine over shared objects, and 81.1\%--90.9\% of all 458 merged or open control-plane fix PRs address safety invariant violations, as shown in \autoref{fig:motivation}(a).

Avoiding these bugs is harder as RL systems rapidly add features such as colocated offloading, asynchronous rollouts, and agent loops, while developers increasingly rely on artificial intelligence (AI) coding agents.
Across 5369 commits in \autoref{fig:motivation}(b), explicitly AI-signed commits grew from 0.4\%--5.2\% in 2025 to 12.8\%--15.3\% in 2026, peaking at 57.7\% in a single month, and modify the control plane at comparable rates to human commits.
Editing a single module can easily violate invariants across steps and workers, such as using rollout weights before transfer finishes, requiring continuous verification as the control plane evolves.

Existing testing and verification techniques do not provide continuous formal guarantees for evolving RL control planes.
\textbf{Systematic testing and simulation}, including controller perturbation and partial simulation~\cite{sieve22,acto23,kamera26}, deterministic simulation~\cite{fdb21}, fuzzing~\cite{mallory23}, and training validation~\cite{plumbline26}, explore finite schedules or concrete runs rather than proving invariants across symbolic capacities.
\textbf{Model and component verification}, including TLA+~\cite{lamport02tla} checking~\cite{tlc99}, model extraction with trace validation~\cite{specula26}, data-plane checkers~\cite{trainverify25}, and audited component verifiers~\cite{veripy26}, check bounded models or isolated components rather than compiling verified control planes across workers.
\textbf{Implementation and generative verification}~\cite{ironfleet15,verdi15,anvil24,welder26,automan25} verifies executable distributed systems or emits refinement proofs, yet applying them to RL requires rewriting backends or proving generator refinement in a verification language rather than adapting Python runtimes, while untrusted proofs require independent auditing.

Our key observation is that although RL systems differ widely in their training, inference, and environment backends, their control planes coordinate the same shared runtime objects through compact discrete state transitions, leaving backend operations in the unmodified data plane.
We present a framework for verifiable control planes in evolving RL systems, shown in \autoref{fig:overview}.
From one specification in a declarative domain-specific language (DSL), our compiler directly translates it into both the standalone Python control plane deployed in production and an aligned Lean~4~\cite{moura21lean4} formal model.
Lean~4 verifies safety invariants on the generated model, and behavioral correspondence with the deployed Python control plane is trusted as part of this compiler in the trusted computing base (TCB) and validated by differential testing, while typed interfaces bind the control plane to the unmodified data plane.
As RL systems evolve, data-plane changes are isolated by these interfaces without verifying the control plane again, while control-plane edits run static error detection, invariant synthesis, and modular proof decomposition to reuse unaffected proofs before an independent auditor validates untrusted proofs.

This paper makes the following contributions.
\begin{itemize}
  \item \textbf{Declarative language and compiler (\autoref{sec:lang}).} We design a declarative DSL for specifying states, invariants, and workflows, together with a compiler that derives concurrency constraints and translates one specification into both an executable control plane and a formal model.
  \item \textbf{Static analysis and modular verification (\autoref{sec:verifier}).} We combine static error detection, invariant synthesis, and modular proof decomposition to catch specification errors early and prevent proof timeouts.
  \item \textbf{Runtime execution and verified evolution (\autoref{sec:evolution}).} We bind the verified control plane to the unmodified data plane through typed interfaces with hardware-aware scheduling and runtime guards, reusing specifications and proofs under auditing as systems evolve.
  \item \textbf{Evaluation across RL systems (\autoref{sec:cases} and \autoref{sec:eval}).} Across verl, slime, and RLinf, we verify 149 workflows covering 88.4\%--92.9\% of bug issues and 92.5\%--96.1\% of fix PRs, uncover 103 unreported bugs with all 38 RLinf bugs confirmed upstream, achieve 93.8\%--98.5\% proof reuse on passed tasks, and adapt across GPUs to eliminate tested violations with control-plane latency below 0.001\% of step time.
\end{itemize}

\section{Background and Motivation}
\label{sec:background}

\subsection{Control Planes in RL Systems}
\label{sec:bg-cp}

RL systems such as verl~\cite{hybridflow25}, slime~\cite{slime25}, and RLinf~\cite{rlinf26} execute an iterative post-training loop over shared GPU clusters.
Each iteration runs rollout generation, environment interaction, reward computation, policy training, weight synchronization, and periodic checkpointing.
Depending on cluster scale, deployments either colocate workers on shared GPUs via offload and engine sleep, or disaggregate actors and rollout engines across GPUs with asynchronous weight transfer.

In the data plane, specialized backends such as PyTorch~\cite{paszke19pytorch}, Fully Sharded Data Parallel (FSDP)~\cite{zhao23fsdp}, Megatron~\cite{narayanan21megatron}, vLLM~\cite{kwon23vllm}, SGLang~\cite{zheng24sglang}, and physics simulators execute the underlying training, inference, communication, and simulation operations.
Across these backends, the control plane coordinates shared runtime objects, including GPU memory, weights and KV caches, trajectory buffers, communication groups, and checkpoints.
Despite differences in their backends, control-plane bugs across verl, slime, and RLinf repeatedly involve these same shared objects.
Across the three systems, 81.1\%--90.9\% of control-plane fix PRs address safety invariant violations directly, while 9.1\%--17.3\% appear as liveness failures such as hangs and resource leaks, many of which stem from violated preconditions, unawaited handles, or incomplete cleanup and reduce to safety properties.

\subsection{Running Example}
\label{sec:bg-example}

\begin{figure}[t]
  \centering
  \definecolor{bugred}{RGB}{165,30,30}
  \begin{lstlisting}[language=Python,basicstyle=\scriptsize\ttfamily,keywordstyle=\bfseries,commentstyle=\color{gray},columns=flexible,xleftmargin=0.4em,escapeinside={(*@}{@*)}]
class EmbodiedRunner:                # runner module
  def init_workers(self):
    self.rollout.init_worker().wait()
    self.actor.init_worker().wait()
    if self.cfg.runner.resume_dir:
      self.global_step = parse_step(resume_dir)
      self.actor.load_checkpoint(...).wait() # (*@\textcolor{bugred}{\textbf{B1}}@*) capacity overflow

  def run(self):
    for step in range(self.global_step, self.max_steps):
      if step % self.sync_interval == 0:     # (*@\textcolor{bugred}{\textbf{B2}}@*) stale weights
        self.update_rollout_weights()
      env_h = self.env.interact(self.env_ch, ...)
      rollout_h = self.rollout.generate(...)
      self.actor.recv_rollout_trajectories(...).wait()
      rollout_h.wait()                       # (*@\textcolor{bugred}{\textbf{B3}}@*) concurrency race
      self.actor.run_training().wait()

class FSDPModelManager:              # model manager module
  def save_checkpoint(self, save_path):
    if self.is_weight_offloaded:
      self.load_param_and_grad(self.device)
    self._strategy.save_checkpoint(...)      # (*@\textcolor{bugred}{\textbf{B4}}@*) incomplete rollback
    if self.is_weight_offloaded:
      self.offload_param_and_grad()
  \end{lstlisting}
  \vspace{-0.1em}
  \caption{Simplified control-plane and data-plane code from RLinf~\texttt{v0.4}. Labels \textbf{B1}--\textbf{B4} mark four recurring bug classes observed across verl, slime, and RLinf.}
  \label{fig:running-example}
  \vspace{-0.6em}
\end{figure}

\autoref{fig:running-example} shows simplified code from the runner and model manager modules of RLinf~\texttt{v0.4}, where the runner manages step scheduling and asynchronous handles while the model manager tracks offload flags and executes checkpoint I/O.
Similar control-plane coupling appears in verl and slime, where we observe four recurring bug classes.

\textbf{B1. Capacity overflow on residency transitions.}
In colocated mode, limited GPU memory often cannot hold the actor weights, optimizer states, rollout weights, and KV caches at the same time.
Loading an actor checkpoint during worker initialization or moving offloaded weights back to GPU during checkpoint saving without coordinating rollout residency or restoring the prior offload state exceeds GPU capacity and causes OOM failures across verl, slime, and RLinf.

\textbf{B2. Stale weights and KV caches.}
When training resumes from a checkpoint whose step is not aligned with the weight synchronization interval, the periodic check in the training loop skips weight synchronization and runs rollout generation with stale weights.
In verl and RLinf, omitting or failing to await KV cache flushing after weight synchronization similarly leaves stale cache entries in the inference engine, degrading training signals and metrics without raising an exception.

\textbf{B3. Concurrency and ordering races.}
Each iteration of the training loop launches asynchronous rollout generation, environment interaction, and trajectory collection across separate workers without mutual exclusion against concurrent memory offloading or weight synchronization.
Releasing rollout GPU memory during active generation or interleaving training steps with asynchronous weight broadcasts causes OOM failures, inconsistent weights, or collective deadlocks.

\textbf{B4. Incomplete rollback on failure.}
If checkpoint saving raises an I/O or communication exception, execution skips the subsequent offload call and leaves actor weights resident on GPU.
Across verl, slime, and RLinf, missing failure cleanup leaves incomplete checkpoints or paused inference workers.

\subsection{Design Requirements}
\label{sec:bg-req}

\begin{figure*}[t]
  \centering
  \includegraphics[width=\textwidth]{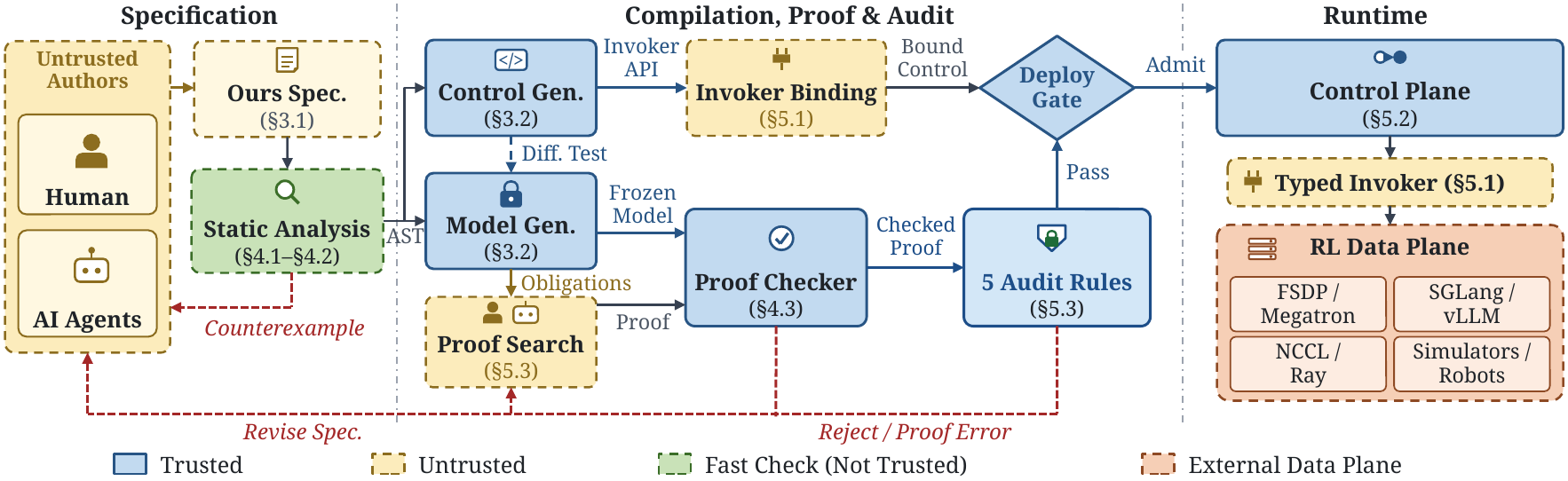}
  \vspace{-1.2em}
  \caption{Overview of our architecture and trust boundaries, instantiating Control Gen in Python and Model Gen in Lean~4.}
  \label{fig:overview}
  \vspace{-0.5em}
\end{figure*}

Preventing \textbf{B1}--\textbf{B4} imposes three requirements.

\textbf{R1. Declarative specification and dual compilation.}
Separating control-plane logic from the rapidly changing data plane requires a declarative DSL that expresses device residency, weight and KV cache consistency, concurrency across workers, and recovery on failure.
To prevent drift as workflows change, the compiler must derive concurrency constraints without manual locks and translate one specification into both an executable control plane and an aligned formal model, as presented in \autoref{sec:lang}.

\textbf{R2. Static analysis and modular verification.}
Specifications authored by developers or coding agents are untrusted and may contain specification errors, requiring formal verification of safety invariants across all valid configurations and workflow call sequences before deployment.
When proof search fails, the prover alone cannot distinguish a defective specification from an incomplete proof, so the verifier must first detect relational bound and guard violations statically with concrete counterexamples.
Moreover, RL workflows enter intermediate states during operations such as checkpoint saving in \textbf{B4} yet must restore clean states across both normal and failure exits, requiring automatic synthesis of boundary invariants and call preconditions.
Finally, to prevent proof timeouts as resource states, workflows, and symbolic parameters grow, obligations must decompose modularly across steps and subsystems, as detailed in \autoref{sec:verifier}.

\textbf{R3. Runtime execution and verified evolution.}
Executing the verified control plane over the unmodified data plane without bypassing invariants requires isolating data-plane operations behind typed interfaces.
In addition, one verified control plane must run across diverse GPU platforms while unverified host loops pass runtime arguments, requiring hardware-aware scheduling and runtime guards to adapt residency and reject invalid host calls.
Finally, evolving control planes requires reusing unaffected specifications and proofs while auditing untrusted proofs, as detailed in \autoref{sec:evolution}.

\section{Control-Plane Language and Compiler}
\label{sec:lang}

\autoref{fig:overview} shows the architecture and trust boundaries of \sys.
Specifications, static analysis, invariant synthesis, and proof search remain outside the TCB, whereas only the compiler, the generated control plane, the Lean~4 proof checker, and the auditor reside inside the TCB.

\subsection{Language Abstractions and Semantics}
\label{sec:lang-design}

Verification languages such as Verus~\cite{verus24} require rewriting coupled Python and GPU codebases with manual loop invariants, whereas standalone specifications such as TLA+ separate formal models from production code and rely on TLC~\cite{tlc99} model checking under fixed bounds.
\Sys models the control plane as a state machine driven by acyclic workflows over finite states, natural numbers, and booleans, leaving outer training loops in the host RL system and data-plane operations behind typed interfaces.
Acyclic workflows terminate in a bounded number of steps, allowing the verifier to verify single workflow calls without loop invariants and generalize safety invariants to arbitrary valid workflow call sequences by induction.
The model executes state transitions serially on a single logical driver thread, where distributed backend failures surface as unified operation failures and each operation either commits or fails cleanly, relying on explicit exception handlers to clean up partial effects.

\begin{figure}[t]
  \centering
  \definecolor{okgreen}{RGB}{25,115,55}
  \begin{lstlisting}[basicstyle=\scriptsize\ttfamily,keywordstyle=\bfseries,commentstyle=\color{gray},columns=flexible,xleftmargin=0.4em,aboveskip=2pt,belowskip=2pt,
    morekeywords={module,param,worker,state,size,assume,guard,op,on,needs,effects,workflow,if,and,move,run,try,except,raise},
    morecomment={[l]{\#}},escapeinside={(*@}{@*)}]
module RLinfBase:
  param actor_bytes, rollout_bytes : nat
  worker actor, rollout
  state placement        : [colocated, disaggregated]
  state actor_weights    : [cpu, gpu] size actor_bytes
  state rollout_weights  : [cpu, gpu] size rollout_bytes
  state kv_cache         : [empty, warm]
  state checkpoint_state : [idle, writing]
  guard:
    placement == colocated => gpu.used <= gpu.capacity # (*@\textcolor{okgreen}{\textbf{B1}}@*)
    rollout_weights.version <= actor_weights.version    # (*@\textcolor{okgreen}{\textbf{B2}}@*)
    kv_cache.version <= rollout_weights.version         # (*@\textcolor{okgreen}{\textbf{B2}}@*)
  op rollout_generate on rollout:
    needs   at(rollout_weights, gpu),   # (*@\textcolor{okgreen}{\textbf{B3}}@*) pins resource
            rollout_weights.version == actor_weights.version,
            kv_cache.version == rollout_weights.version
    effects move(kv_cache, warm)
  op actor_train on actor:
    needs   at(actor_weights, gpu)
    effects actor_weights.version += 1  # (*@\textcolor{okgreen}{\textbf{B3}}@*) version lock
  workflow save():        # inv: at(actor_weights, cpu)
    if placement == colocated and at(actor_weights, cpu)
       and gpu.used + actor_bytes > gpu.capacity:
      move(rollout_weights, cpu)        # (*@\textcolor{okgreen}{\textbf{B1}}@*) offload
    move(actor_weights, gpu)
    move(checkpoint_state, writing)
    try:
      run commit_checkpoint    # checkpoint_state -> idle
      move(actor_weights, cpu) # restore cpu residency
    except:
      run cleanup_checkpoint   # (*@\textcolor{okgreen}{\textbf{B4}}@*) checkpoint_state -> idle
      move(actor_weights, cpu) # (*@\textcolor{okgreen}{\textbf{B4}}@*) restore cpu residency
      raise
  \end{lstlisting}
  \vspace{0.2em}
  \caption{Control-plane specification excerpt extracted from RLinf~\texttt{v0.4} for the running example in \autoref{fig:running-example}. Safety invariants, concurrency constraints, and exception rollback address \textbf{B1}--\textbf{B4}.}
  \label{fig:sysl-example}
  \vspace{-0.7em}
\end{figure}

\begin{figure*}[t]
  \centering
  \begin{minipage}[t]{0.495\textwidth}
    \begin{lstlisting}[language=Python,basicstyle=\scriptsize\ttfamily,keywordstyle=\bfseries,commentstyle=\color{gray},columns=flexible,xleftmargin=0.4em,aboveskip=2pt,belowskip=2pt]
def move_rollout_weights(cfg, s, val):   # normal + pin
  if s.rollout_weights == val: return s
  if s.rollout == "rollout_generate": raise KernelError
  return _check_guard(cfg, replace(s, rollout_weights=val))

def save(self):                          # normal + fault
  cfg = self.config   # ... residency moves & restore
  try:
    self.state = begin_commit_checkpoint(cfg, self.state)
    try: self.invoker.commit_checkpoint()
    except BaseException:
      self.state = fail_commit_checkpoint(self.state); raise
    self.state = end_commit_checkpoint(cfg, self.state)
  except (KernelError, KeyboardInterrupt, SystemExit): raise
  except BaseException:
    self.state = begin_cleanup_checkpoint(cfg, self.state)
    try: self.invoker.cleanup_checkpoint()
    except BaseException:
      self.state = fail_cleanup_checkpoint(self.state); raise
    self.state = end_cleanup_checkpoint(cfg, self.state); raise
    \end{lstlisting}
    \vspace{0.25em}
    \centerline{\footnotesize (a) Compiled Python control plane}
  \end{minipage}
  \hfill
  \begin{minipage}[t]{0.485\textwidth}
    \begin{lstlisting}[basicstyle=\scriptsize\ttfamily,keywordstyle=\bfseries,commentstyle=\color{gray},columns=flexible,xleftmargin=0.4em,aboveskip=2pt,belowskip=2pt,
      morekeywords={def,if,then,else,match,with,fun,some,none},
      morecomment={[l]{--}}]
def move_rollout_weights (cfg : Config) (s : State) (v) :=
  if s.rollout_weights == v then some s
  else if s.rollout == .rollout_generate then none
  else checkGuard cfg { s with rollout_weights := v }

def workflow_save (cfg : Config) (s : State) (fault) :=
  -- ... residency moves & restore
  match fault with
  | some 0 =>                              -- fault path
      bindState (begin_commit_checkpoint cfg s) fun s =>
      bindState (fail_commit_checkpoint s) fun s =>
      bindState (begin_cleanup_checkpoint cfg s) fun s =>
      end_cleanup_checkpoint cfg s
  | _ =>                                   -- normal path
      bindState (begin_commit_checkpoint cfg s) fun s =>
      end_commit_checkpoint cfg s

def fail_cleanup_checkpoint (s : State) : Option State :=
  if s.actor != .cleanup_checkpoint then none
  else some { s with actor := .idle }
    \end{lstlisting}
    \vspace{0.25em}
    \centerline{\footnotesize (b) Compiled Lean~4 formal model}
  \end{minipage}
  \vspace{0.3em}
  \caption{Dual compilation from \autoref{fig:sysl-example}. One specification compiles into an executable Python control plane and a frozen Lean~4 model.}
  \label{fig:dual-codegen}
  \vspace{-0.7em}
\end{figure*}

\textbf{State abstractions and safety invariants.}
In \autoref{fig:sysl-example}, \sys annotates resource states with symbolic memory footprints and aggregates resident usage across imported modules against hardware capacities.
To track consistency across workers, shared resources such as weights and KV caches carry a logical version that increments on writes and copies upon synchronization.
Safety invariants over them hold initially and after every committed transition, preventing \textbf{B1} and \textbf{B2} across symbolic hardware configurations.

\textbf{Derived concurrency constraints.}
Manual locks and synchronization invariants drift from resource dependencies as developers and coding agents revise workflows.
\Sys omits manual locks and derives three rules directly from each operation's preconditions and effects to prevent \textbf{B3}.
Each worker runs at most one operation, any placement required in preconditions is pinned against conflicting moves, and an operation cannot modify a resource version while another worker runs an operation whose preconditions reference that version.
In \autoref{fig:sysl-example}, running rollout generation pins rollout weights on GPU and blocks actor training from incrementing the actor weight version.
For asynchronous launches, a linear handle rule requires awaiting each handle once per path.

\textbf{Failure transitions and rollback.}
Modeling operations only as atomic successes leaves backend exceptions unverified, while encoding intermediate failure states manually easily misses recovery paths.
\Sys models each operation as separate atomic begin, commit, and fail transitions over resource states, versions, and worker status, so a failed operation releases its worker without committing effects.
Any move or operation that violates a precondition, concurrency rule, or safety invariant is rejected without modifying state.
To prevent \textbf{B4}, each fallible operation in a protected block compiles to a fault branch that runs its fail transition, aborts unawaited handles, and executes the cleanup handler in \autoref{fig:sysl-example}, verifying every exception path.

\subsection{Control Plane and Model Generation}
\label{sec:lang-codegen}

The compiler frontend constructs a shared abstract syntax tree and symbol table containing the validated specification and derived concurrency constraints, and passes them to both code generators.
Written in 415 lines of code (LOC), the Python generator emits the control plane and typed invoker using only the standard library, whereas the 817~LOC Lean~4 generator emits the frozen model, proof obligations, and audit contract.

As illustrated in \autoref{fig:dual-codegen}, both generators translate each specification construct directly without optimization passes and preserve behavioral correspondence through two rules.
\textbf{Callback erasure at operation boundaries.}
Every external callback executes strictly between an atomic begin transition and an atomic commit or fail transition, and each resource move validates its target state before invoking the backend and commits only on return.
Erasing these backend callbacks recovers the exact pure transition sequence in Lean~4.
\textbf{Deterministic failure projection.}
The generated Python control plane treats runtime control errors as rejected calls without state mutation and propagates system interrupts as immediate process termination, while projecting any backend exception inside a protected block onto the corresponding fault branch in the Lean~4 model, running the same handle abort and cleanup sequence.
Cleanup callbacks use the same wrappers, so cleanup failure leaves transaction state unclosed and propagates the error, causing runtime guards to block dependent steps.

To validate behavioral equivalence between the two generators, differential testing runs identical hardware configurations, randomized and adversarial transitions, and workflow call sequences on both the generated Python control plane and the executable Lean~4 model.
At every step, both outputs must agree on acceptance, failures, and every state field.
Any mismatch identifies the first diverging step, while compiler correctness remains a TCB assumption.

\section{Static Analysis and Modular Verification}
\label{sec:verifier}

\begin{figure}[t]
  \centering
  \includegraphics[width=\linewidth]{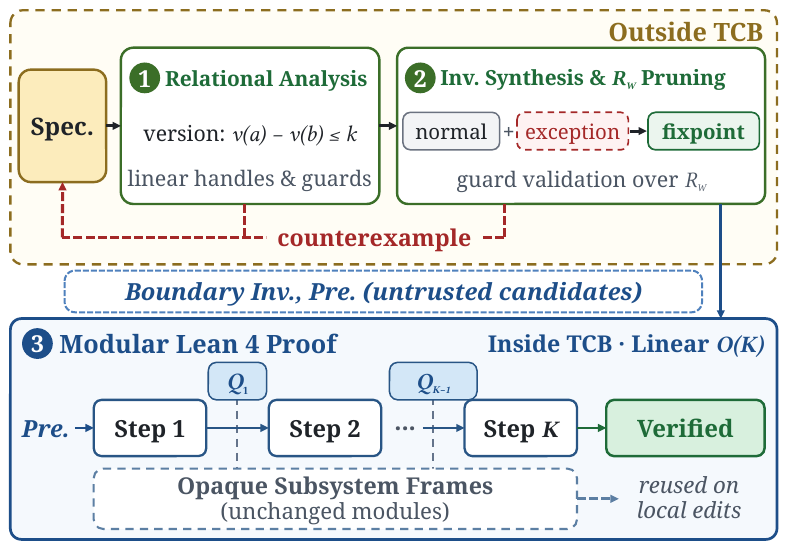}
  \vspace{-0.8em}
  \caption{Our verification pipeline, separating untrusted static analysis and invariant synthesis from modular Lean~4 proofs.}
  \label{fig:verifier}
  \vspace{-0.5em}
\end{figure}

Submitting an untrusted specification directly to a theorem prover fails to distinguish specification errors from incomplete proof search, fails on unreachable states without boundary invariants, and times out over large states and symbolic hardware capacities.
To satisfy \textbf{R2}, \sys separates verification into two layers in \autoref{fig:verifier}, combining untrusted static analysis and invariant synthesis outside the TCB with modular Lean~4 proofs inside the TCB.

\subsection{Relational Bounds and Workflow Analysis}
\label{sec:verifier-static}

Extracting or revising a control-plane specification often introduces local specification errors, such as violating a boolean safety guard in \textbf{B1}, skipping weight synchronization on a resume path in \textbf{B2}, or violating concurrency and linear handle rules in \textbf{B3}.
Catching these defects before proving requires fast diagnostics without an external solver.
Checking exact version equality rejects valid asynchronous rollouts under bounded staleness, whereas satisfiability modulo theories (SMT) solvers add external dependencies and latency.

Outside the TCB, \sys first analyzes each workflow over finite state domains by adapting a discrete version difference bound matrix (DBM)~\cite{dill90dbm} tracking pairwise bounds $v(a) - v(b) \le k$ over logical versions $v(a)$ and $v(b)$ of shared resources $a$ and $b$ for integer bound $k$, closed under shortest paths, capturing both exact equality and bounded asynchronous staleness such as keeping actor weights at most one step ahead of rollout weights.
Starting from global version guards, the analyzer tracks version increments and copies, tightens bounds using branch conditions, joins them conservatively where branches merge, and propagates bounds from each failure point into cleanup handlers.
In the same pass, it validates concurrency and linear handle rules, evaluates boolean guards over tracked domains, and reports the location and violated constraint on failure.

\subsection{Invariant Synthesis and Guard Validation}
\label{sec:verifier-inv}

RL workflows enter intermediate states during execution, such as loading offloaded weights onto GPU or marking a checkpoint as writing in \textbf{B4}, yet both normal completion and rollback on failure must restore clean states before the next call.
Without boundary invariants, both guard validation and capacity proofs fail on unreachable states.
Maintaining these invariants manually is difficult as workflows evolve.

\textbf{Invariant and precondition synthesis.}
Outside the TCB, \sys builds a generic candidate pool over each state variable $x$ with initial value $v_0$, domain value $v$, and controlling mode state $m$ at value $v_m$, consisting of initial equalities $x = v_0$, value exclusions $x \neq v$, and conditional implications $m = v_m \Rightarrow x = v_0$ between states sharing any boolean or capacity guard.
The analyzer then executes every workflow over abstract state domains across normal, rollback, and exception exits, iteratively dropping any violated candidate until reaching a fixed point.
To synthesize call preconditions, \sys traverses the acyclic call graph from callees to callers, propagating operation preconditions via workflow arguments.

\textbf{Guard validation across modules.}
Checking each workflow in isolation misses conflicts across workflows, such as one workflow leaving critic weights on GPU under colocated placement while another moves rollout weights onto GPU, whereas enumerating all mode switches across modules grows exponentially.
Using the synthesized invariants, \sys validates pure boolean guards across modules for workflows with direct resource moves, while Lean~4 proves all state transitions and symbolic capacity guards.
For each such workflow $W$, the analyzer restricts state domains using unconditional invariants and initializes a relevant state set $R_W$ with all states referenced by $W$ or sharing a guard with its moved states.
It then closes $R_W$ backward along conditional invariants $m = v_m \Rightarrow x = v_0$ to include controlling mode switches such as placement mode while pruning unrelated subsystems.
Enumerating reachable mode switch combinations within $R_W$, it evaluates affected guards over finite domains and reports any violated guard with a concrete counterexample.

\textbf{Minimizing conditional invariants.}
Invariant synthesis often retains redundant conditional invariants that increase Lean~4 proof effort and break as workflows evolve, while pruning only against boolean guards drops implications needed for symbolic capacity proofs.
After removing trivial implications, \sys greedily deletes each conditional invariant whose removal preserves inductive closure and boolean guard safety, while retaining implications from mode switches to resources in capacity guards.
These synthesized boundary invariants and call preconditions enter the Lean~4 model as untrusted candidates that must be proved independently.

\subsection{Proof Obligations and Modular Decomposition}
\label{sec:verifier-modular}

Verifying production RL control planes requires proving safety invariants over resource states and workflows across multiple modules under symbolic hardware capacities and arbitrary operation failures.
Bounded model checking fixes concrete capacities and finite traces, whereas monolithic deductive proofs inline sequential transitions over the full global state, causing proof size to grow exponentially across branches and requiring global proof edits whenever one module changes.
SMT solvers can verify individual transitions, but trusting a large external solver enlarges the TCB and requires solving constraints from scratch after each edit.
Lean~4 instead checks modular subsystem proofs inside a small kernel, enabling proof reuse as specifications evolve.

Inside the TCB, \sys generates three families of Lean~4 proof obligations that hold for every hardware configuration satisfying the deployment assumptions.
First, action guard preservation proves that the initial state satisfies all global safety guards and that every accepted atomic step preserves them across arbitrary action traces.
Second, resource pin protection generates one theorem for each pinned state proving that moving that resource is rejected whenever an operation requiring it runs on any worker, preventing concurrency races in \textbf{B3}.
Third, workflow progress and inductive closure prove that from any state satisfying the boundary invariant, every workflow invoked under its call precondition produces a valid next state and restores the boundary invariant across normal and fault branches, establishing safety across symbolic hardware capacities and exception paths in \textbf{B1}, \textbf{B2}, and \textbf{B4}.
Induction then extends this guarantee from single calls to arbitrary valid workflow sequences.

To prevent exponential proof growth across large states and branches, \sys combines modular step decomposition with subsystem framing, as illustrated in \autoref{fig:verifier}.
In the generated Lean~4 model, adjacent workflow steps compose through a non-inlined combinator that prevents Lean~4 from expanding transitions across step boundaries.
Proofs therefore summarize each step output with an intermediate assertion $Q_i$ and prove the remaining steps from any state satisfying $Q_i$ without expanding prior branches, reducing proof size from exponential across branches to linear $O(K)$ in workflow length $K$.
Across modules, global guards and the boundary invariant decompose into subsystem predicates coupled only through linear capacity sums proved by Lean~4 linear arithmetic.
Consequently, steps in one module carry unchanged subsystem predicates across step boundaries as opaque frames without inspecting unrelated state fields, allowing unaffected subsystem lemmas to remain reusable during evolution.

\section{Runtime Execution and System Evolution}
\label{sec:evolution}

Once a specification passes verification, \sys deploys the verified control plane over the unmodified data plane and sustains its guarantees as systems evolve.
To satisfy \textbf{R3}, \sys combines typed invokers, hardware-aware scheduling and runtime guards, and audited incremental evolution.

\subsection{Data-Plane Integration via Typed Invokers}
\label{sec:evo-bind}

\Sys binds the verified control plane to the unmodified data plane through a generated abstract invoker with one typed method per movable resource and declared operation.
Synchronous operations map to blocking callbacks, whereas asynchronous launches return future handles matching distributed runtimes such as Ray~\cite{moritz18ray} and asynchronous inference engines.
Each RL system implements a concrete subclass that forwards calls to existing training, inference, and environment backends, and instantiating the invoker at startup rejects any unbound method after specification changes.

During execution, the control plane stores state in immutable records so callbacks cannot modify resource states, versions, or worker status directly, and skips backend callbacks whenever a resource is already at the target placement.
The concrete invoker lies outside the TCB and is assumed to forward each callback faithfully.
Replacing the concrete invoker with a reference invoker also enables deterministic fault injection testing before live GPU execution.

\subsection{Hardware-Aware Scheduling and Runtime Guards}
\label{sec:evo-hw}

Production RL jobs run across diverse GPU platforms and container host memory limits.
Fixed offload policies either incur unnecessary transfers on large GPUs or trigger OOM failures on smaller GPUs.
In addition, Lean~4 proves safety for valid control-plane workflow sequences, whereas unverified host loops can still pass stale steps or misorder calls.

\Sys adapts one verified control plane across cluster configurations through startup capacity checks and adaptive residency scheduling.
At initialization, a lightweight host probe queries visible GPU memory and container cgroup memory limits, reserves a configurable safety margin for activations and allocator fragmentation, and populates an immutable configuration record with sharded resource footprints computed from model size, precision, and parallelism configuration.
Constructing the control plane immediately checks all declared deployment assumptions and initial global guards.
Whenever a node or container lacks sufficient GPU or host memory, initialization raises a runtime control error before allocating workers or loading model weights.

During training, workflows compare resident memory usage against configured capacities inside conditional branches, keeping weights resident on large GPUs and triggering offload only when a move would exceed a capacity guard.
Every atomic resource move, operation launch, and operation completion also executes inline runtime checks over value domains, derived concurrency constraints, operation preconditions, and global safety guards.
Whenever unverified host loops pass a stale resume step, launch a conflicting collective operation, or request an unsafe offload, the control plane raises an error in microseconds before any backend callback, leaving control-plane state and device residency unchanged.

\subsection{Incremental Evolution and Proof Auditing}
\label{sec:evo-audit}

To sustain verification across frequent feature additions and bug fixes, \sys maintains proofs incrementally rather than proving the control plane from scratch on each edit.
Compiling a modified specification regenerates the Python control plane, formal model, and audit contract while preserving existing proofs.
Static analysis first catches specification errors while invariant synthesis produces boundary invariants and call preconditions.
Checking the preserved proofs against the new audit contract then isolates affected obligations, passing unchanged theorems while reporting localized goals for new or invalidated theorems.
Bug fixes that do not change the specification require no proof edits.
When an edit adds states, guards, or steps inside one module, modular step decomposition and subsystem framing preserve lemmas across unaffected modules, confining proof edits to that module's invariants, modified branches, and callers in the call graph.

Proof edits from contributors or coding agents remain untrusted proofs, since local compilation alone cannot detect altered models, weakened theorem signatures, cached artifacts, or nonstandard axioms.
Before deployment, an independent auditor inside the TCB enforces five audit rules that link the source specification directly to the Lean~4 kernel.
For specification consistency, it regenerates the model and audit contract in memory to verify that the files on disk match and binds every obligation to its exact qualified signature with explicit arguments.
For clean kernel checking, it rejects unsafe or external execution hooks and compiles all files from scratch in an isolated directory under a pinned toolchain.
For soundness, it checks transitive axiom dependencies and accepts only standard axioms, rejecting unproven placeholders, custom axioms, and unverified native evaluation.

\section{Case Studies}
\label{sec:cases}

\begin{figure}[t!]
  \centering
  \includegraphics[width=\linewidth]{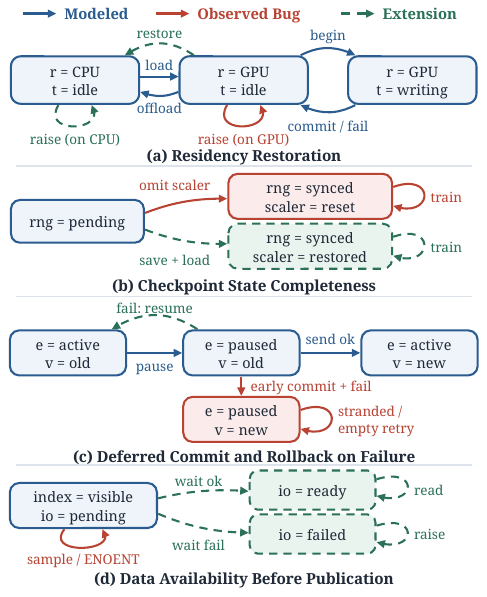}
  \vspace{-1.0em}
  \caption{Projected state transitions for four defect families uncovered across verl, slime, and RLinf.}
  \label{fig:case-studies}
  \vspace{-0.7em}
\end{figure}

Guided by the control-plane specifications built in \sys, we inspected the latest development branches of verl, slime, and RLinf and \textbf{reproduced 103 previously unreported control-plane defects}, comprising 27 in verl, 38 in slime, and 38 in RLinf.
Upstream RLinf maintainers \textbf{have confirmed all 38 reported defects}, and we have also reported the verl and slime defects upstream, with initial community fix PRs already opened.
These defects fall into two patterns, namely missing failure paths or state variables in modeled workflows and violations of known invariants in similar workflows. \autoref{fig:case-studies} shows four defect families observed across all three systems.

\subsection{Defects in Modeled Workflows}
\label{sec:case-modeled}

\textbf{Case 1. Residency restoration.}
Historical offload fixes in RLinf require checkpoint saving to load offloaded actor weights and optimizer states onto GPU temporarily and restore prior residency upon exit. Our initial model enforced restoration on normal exit while resetting only the transaction state on failure, as shown in \autoref{fig:case-studies}(a).
Inspecting all workflow exits revealed that an I/O exception during saving skips offload cleanup and leaves 64~MiB of actor and optimizer tensors on GPU in controlled CUDA tests, with analogous omissions in checkpoint loading and reward failure paths.
Both verl and slime exhibit the same defect when asynchronous log-probability calculation, training, or checkpointing fails under offloading. Adding residency postconditions across both normal and failure exits eliminates these leaks.

\textbf{Case 2. Checkpoint state completeness.}
Historical resume fixes in RLinf tracked per-rank random generator state separately to block training before restoration finishes.
Inspecting the same save and restore workflow for auxiliary training state revealed that RLinf mixed-precision checkpoints save learning-rate schedulers and random states while omitting gradient scaler state, resetting scaling factors upon resume as shown in \autoref{fig:case-studies}(b).
This pattern recurs with missing gradient scalers in verl and unsaved reference model snapshots in slime. Splitting the ready state to track auxiliary state blocks resuming from incomplete checkpoints.

\subsection{Invariant Transfer to Similar Workflows}
\label{sec:case-transfer}

\textbf{Case 3. Deferred commit and rollback on failure.}
In checkpoint and router registration workflows, our initial models commit state transitions only after backend calls succeed and release transient state upon failure.
Transferring this contract to weight synchronization and inference pause workflows in slime exposed that distributed synchronization increments weight versions before broadcast finishes and lacks exception handling after pausing inference engines, leaving engines permanently paused with a desynchronized version on broadcast failure, as shown in \autoref{fig:case-studies}(c).
Similar defects occur in verl and RLinf when failed synchronizations leave communication groups unreleased, admission gates closed, or sender weight snapshots overwritten. Deferring commits and adding recovery edges eliminate these states.

\textbf{Case 4. Data availability before publication.}
Historical replay buffer fixes in RLinf prevented checkpoint indices from referencing evicted trajectories, establishing that any published index entry must already be durable and readable.
Transferring this visibility invariant to background persistence in RLinf revealed that disabling in-memory caching exposes newly added trajectories to online sampling before disk writes finish, raising file-not-found errors under controlled timing and leaving partial files on failure, as shown in \autoref{fig:case-studies}(d).
Both verl and slime exhibit the same premature publication in distributed checkpointing by advancing checkpoint trackers before all shard or scheduler state writes complete. Tracking write completion and failures blocks premature visibility.

\section{Evaluation}
\label{sec:eval}

We evaluate \sys on verl~\texttt{v0.9.1}, slime~\texttt{v0.4.0}, and RLinf~\texttt{v0.4} across four dimensions, namely specification coverage and verification cost in \autoref{sec:eval-coverage}, defect discovery and incremental evolution in \autoref{sec:eval-evo}, hardware-aware scheduling in \autoref{sec:eval-hw}, and runtime guards and scaling overhead in \autoref{sec:eval-runtime}.
Verification, ablation, and agent evolution experiments run on a 16-core AMD Ryzen~9 9950X3D2 host with 48~GiB RAM using Lean~4~\texttt{v4.19.0}.
GPU scheduling, runtime guard, and scaling experiments run on unmodified upstream backends across 24~GiB RTX~4090, 72~GiB RTX~PRO~5000, 80~GiB A800, and 96~GiB H20 GPUs over 3 warmup and 20 steady-state steps.

\subsection{Specification Coverage and Verification Cost}
\label{sec:eval-coverage}

\begin{table}[t]
  \centering
  \footnotesize
  \renewcommand{\arraystretch}{1.12}
  \setlength{\tabcolsep}{4.5pt}
  \caption{Control-plane specification footprint and historical defect coverage across verl, slime, and RLinf compiled by one compiler. Spec, Invoker, and Proof LOC exclude blanks and comments.}
  \begin{tabularx}{\columnwidth}{@{} X lll @{}}
    \toprule
    \multirow{2}{*}{\textbf{Metric}} & \textbf{verl} & \textbf{slime} & \textbf{RLinf} \\
    & {\scriptsize v0.9.1} & {\scriptsize v0.4.0} & {\scriptsize v0.4} \\
    \midrule
    \rowcolor{black!6} \multicolumn{4}{@{}l@{}}{\textbf{Control-plane specification footprint}} \\
    Spec files & 10 & 8 & 13 \\
    Spec LOC & 1176 & 1364 & 2035 \\
    Invoker LOC & 679 & 674 & 1046 \\
    Proof LOC & 5821 & 6574 & 8277 \\
    Resource states & 53 & 63 & 89 \\
    Atomic operations & 154 & 166 & 273 \\
    Workflows & 41 & 41 & 67 \\
    \midrule
    \rowcolor{black!6} \multicolumn{4}{@{}l@{}}{\textbf{Historical control-plane defect coverage}} \\
    Bug reports & 167/189 & 39/44 & 26/28 \\
    \textbf{Issue coverage} & \textbf{88.4\%} & \textbf{88.6\%} & \textbf{92.9\%} \\
    Fix PRs & 235/254 & 121/127 & 74/77 \\
    \textbf{PR coverage} & \textbf{92.5\%} & \textbf{95.3\%} & \textbf{96.1\%} \\
    \bottomrule
  \end{tabularx}
  \label{tab:eval-coverage}
  \vspace{-0.4em}
\end{table}

\begin{table}[t]
  \centering
  \footnotesize
  \renewcommand{\arraystretch}{1.12}
  \setlength{\tabcolsep}{4.5pt}
  \caption{Cold verification time and memory over 149 workflows.}
  \begin{tabularx}{\columnwidth}{@{} X lll @{}}
    \toprule
    \multirow{2}{*}{\textbf{Stage / Metric}} & \textbf{verl} & \textbf{slime} & \textbf{RLinf} \\
    & {\scriptsize v0.9.1} & {\scriptsize v0.4.0} & {\scriptsize v0.4} \\
    \midrule
    Proof obligations & 100 & 108 & 163 \\
    \midrule
    \rowcolor{black!6} \multicolumn{4}{@{}l@{}}{\textbf{Verification stage breakdown}} \\
    Static analysis \& codegen (s) & 4.17 & 2.50 & 3.75 \\
    Model compilation (s) & 14.02 & 15.61 & 45.88 \\
    Proof checking (s) & 45.73 & 38.16 & 104.31 \\
    Mechanical audit (s) & 1.72 & 2.00 & 3.03 \\
    \midrule
    \textbf{End-to-end wall time (s)} & \textbf{65.64} & \textbf{58.27} & \textbf{156.97} \\
    \textbf{Peak memory (GiB)} & \textbf{2.71} & \textbf{3.41} & \textbf{2.91} \\
    \bottomrule
  \end{tabularx}
  \label{tab:eval-ver-cost}
  \vspace{-0.4em}
\end{table}

\begin{figure}[t]
  \centering
  \includegraphics[width=\linewidth]{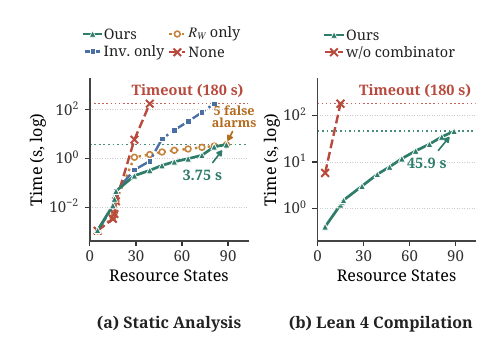}
  \vspace{-0.8em}
  \caption{Verification scalability and ablation along RLinf modules (5--89 states), comparing static optimizations in (a) and Lean~4 compilation with and without the non-inlined combinator in (b).}
  \label{fig:eval-ver-scaling}
  \vspace{-0.5em}
\end{figure}

\textbf{Footprint and historical coverage.}
With one unmodified compiler, compact declarative specifications capture most historical control-plane defects across all three RL systems.
In \autoref{tab:eval-coverage}, our specifications span 1176~LOC--2035~LOC with 674~LOC--1046~LOC of invoker bindings and 5821~LOC--8277~LOC of Lean~4 proofs, while RLinf uses more states and workflows to coordinate embodied environments and robot interfaces alongside training and inference.
We count a defect as covered only when an explicit invariant, precondition, derived lock, or verified rollback directly enforces its trigger condition, covering 88.4\%--92.9\% of all 261 control-plane bug issues and 92.5\%--96.1\% of all 458 control-plane fix PRs.
The remaining uncovered cases are coupled with data-plane implementation details, such as memory and communication libraries, tensor kernels, and performance tuning.
In particular, verl integrates more training, inference, and communication backends, yielding more such cases.

\textbf{Verification cost and scalability ablation.}
Checking verified production RL control planes fits into routine continuous integration, completing from scratch within a few minutes on a commodity workstation.
In \autoref{tab:eval-ver-cost}, cold verification across 100--163 proof obligations takes 58.27~s--156.97~s and 2.71~GiB--3.41~GiB of peak memory, with static analysis, code generation, and auditing together under 7~s.
Verification time depends on workflow coupling rather than state count alone, so verl takes longer than slime despite fewer states because its workflows share more state during static analysis and proof checking.
Our ablation across 13 RLinf module prefixes spanning 5--89 states under a 180~s timeout in \autoref{fig:eval-ver-scaling} confirms that all three compiler optimizations are necessary.
In \autoref{fig:eval-ver-scaling}(a), disabling both static optimizations times out at 39 states, invariant synthesis alone still times out at 81 states, and $R_W$ pruning alone rejects 5 valid workflows without boundary invariants, whereas combining both finishes all 89 states in 3.75~s with zero false alarms.
In \autoref{fig:eval-ver-scaling}(b), direct inlining expands sequential transition terms exponentially, slowing even the 5-state baseline by 13.7$\times$ and timing out at 15 states, whereas our non-inlined combinator keeps Lean~4 model compilation under 46~s up to 89 states.

\textbf{Warm verification and audit integrity.}
Model caching speeds up iterative proof development while layered mechanical auditing blocks proof tampering at low cost.
When only proofs change, reusing the compiled formal model skips 14.02~s--45.88~s of model compilation and lowers Lean~4 proof checking and auditing to 40.17~s--107.94~s, giving a 1.29$\times$--1.43$\times$ speedup over cold Lean~4 verification with the largest gain on RLinf, while auditing one compiled theorem takes 0.09~s--0.10~s.
The auditor blocks all eight injected tampering attacks, rejecting modified frozen files and forbidden constructs in 0.1~ms--0.4~ms before catching nonstandard axioms and weakened theorem signatures in the Lean~4 kernel within 4.0~s--4.1~s.
In addition, differential testing between the generated Python control planes and executable Lean~4 models across all 149 workflows under both offloading and resident capacity profiles runs 6000 transitions and 1200 workflow calls with zero mismatches across all state, version, and worker fields.

\subsection{Bug Discovery and Incremental Evolution}
\label{sec:eval-evo}

\begin{figure*}[t]
  \centering
  \includegraphics[width=\textwidth]{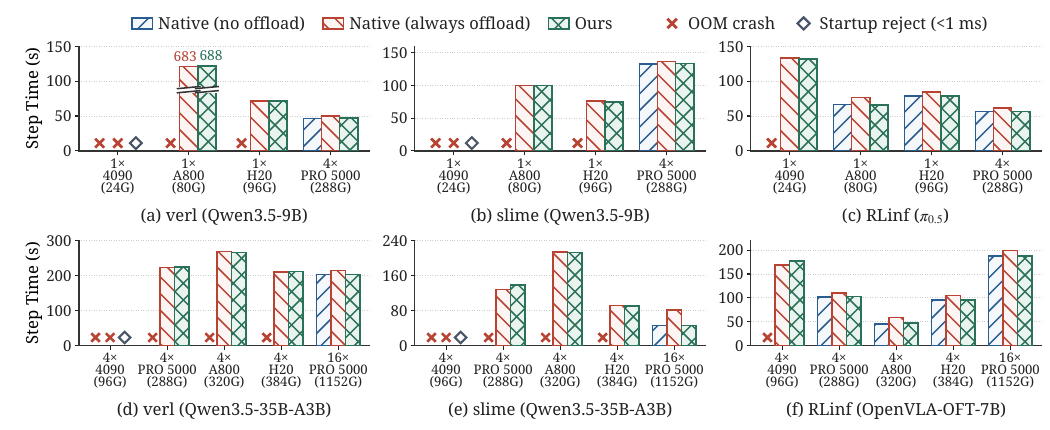}
  \vspace{-0.8em}
  \caption{Hardware-aware scheduling with one specification across (a)--(c) 9B and $\pi_{0.5}$ and (d)--(f) 35B and OpenVLA-OFT-7B workloads by aggregate GPU memory (GiB). Bars order Native (no offload), Native (always offload), and Ours left to right.}
  \label{fig:eval-hw-sched}
  \vspace{-0.5em}
\end{figure*}

\begin{table}[t]
  \centering
  \footnotesize
  \renewcommand{\arraystretch}{1.12}
  \setlength{\tabcolsep}{2.0pt}
  \caption{Incremental control-plane evolution across 103 tasks under a 25~min timeout excluding Lean~4 lock wait. Times average all $N$ tasks including timeouts, verified counts include timed-out runs passing auditing, and $\Delta$LOC and proof reuse average passed tasks.}
  \begin{tabularx}{\columnwidth}{@{} X lll @{}}
    \toprule
    \multirow{2}{*}{\textbf{Agent / Metric}} & \textbf{verl} & \textbf{slime} & \textbf{RLinf} \\
    & {\scriptsize v0.9.1} & {\scriptsize v0.4.0} & {\scriptsize v0.4} \\
    \midrule
    Evolution tasks ($N$) & 27 & 38 & 38 \\
    \midrule
    \rowcolor{black!6} \multicolumn{4}{@{}l@{}}{\textbf{GPT-6.2 Astra on OpenCode}} \\
    Verified \& audited & 27 {\scriptsize(100.0\%)} & 38 {\scriptsize(100.0\%)} & 38 {\scriptsize(100.0\%)} \\
    \textbf{End-to-end passed} & \textbf{20} {\scriptsize(74.1\%)} & \textbf{24} {\scriptsize(63.2\%)} & \textbf{19} {\scriptsize(50.0\%)} \\
    Spec / Proof $\Delta$LOC & 20.1 / 78.3 & 19.1 / 37.5 & 22.7 / 74.0 \\
    Invoker $\Delta$LOC & 0.0 & 1.2 & 0.0 \\
    Audited proof reuse & \textbf{95.3\%} & \textbf{98.2\%} & \textbf{98.5\%} \\
    Active/LLM/Lean~4 time {\scriptsize(min)} & 9.1/3.2/5.5 & 8.8/3.3/5.4 & 16.4/5.1/10.1 \\
    \midrule
    \rowcolor{black!6} \multicolumn{4}{@{}l@{}}{\textbf{DeepSeek-V4.1-Flash on OpenCode}} \\
    Verified \& audited & 25 {\scriptsize(92.6\%)} & 37 {\scriptsize(97.4\%)} & 23 {\scriptsize(60.5\%)} \\
    \textbf{End-to-end passed} & \textbf{20} {\scriptsize(74.1\%)} & \textbf{28} {\scriptsize(73.7\%)} & \textbf{8} {\scriptsize(21.1\%)} \\
    Spec / Proof $\Delta$LOC & 25.8 / 155.6 & 26.5 / 103.9 & 38.6 / 174.8 \\
    Invoker $\Delta$LOC & 3.4 & 1.2 & 1.9 \\
    Audited proof reuse & \textbf{93.8\%} & \textbf{97.3\%} & \textbf{95.7\%} \\
    Active/LLM/Lean~4 time {\scriptsize(min)} & 12.6/3.8/8.0 & 13.7/3.8/9.7 & 22.3/6.3/15.5 \\
    \bottomrule
  \end{tabularx}
  \label{tab:eval-evo}
  \vspace{-0.4em}
\end{table}

\textbf{Unreported defect discovery.}
Comparing active upstream commits against the invariants, preconditions, and rollback contracts declared in our compiled specifications exposes latent control-plane defects through structured code inspection.
Out of 168 candidates, manual reproduction confirms 142 real control-plane defects with only 21 false positives, while the remaining 5 involve removed code or data-plane logic.
Excluding 25 reported issues and 14 prior fixes leaves 103 unreported defects for evaluating incremental evolution.

\textbf{Incremental evolution effort.}
Modular specifications and proof reuse enable coding agents to fix real control-plane defects with localized edits and minimal invoker changes.
We evaluate GPT-6.2 Astra and DeepSeek-V4.1-Flash on OpenCode across all 103 isolated tasks from frozen baselines without history or patches, using an external harness that enforces compilation, mechanical auditing, and hidden behavioral and rollback oracles.
In \autoref{tab:eval-evo}, GPT-6.2 Astra passes 63 of 103 tasks while keeping all 103 runs verified and audited, and DeepSeek-V4.1-Flash passes 56 of 103 tasks with 85 verified runs.
Across both agents, passed tasks modify only 19.1~LOC--38.6~LOC of specifications, reuse 93.8\%--98.5\% of audited baseline proofs, and change invoker bindings by at most 3.4~LOC on average, keeping fixes decoupled from data-plane backends.
Across all three systems, Lean~4 checking exceeds large language model (LLM) inference time.
Consequently, DeepSeek-V4.1-Flash reaches 73.7\%--74.1\% on verl and slime, where verification is faster, but falls to 21.1\% on RLinf as longer proofs incur 24 timeouts in 38 runs.

\textbf{Failure analysis and audit enforcement.}
Mechanical auditing accepts no invalid proofs across all 206 runs and blocks 9 DeepSeek-V4.1-Flash runs that pass hidden behavioral oracles without completing all proof obligations.
Aside from one timeout, all 39 remaining failures of GPT-6.2 Astra preserve every existing invariant while omitting part of the intended fix, showing that even when an agent cannot complete a task, \sys never admits an unverified patch or introduces a safety regression.
Specifically, pass rates reach 85.0\%--100.0\% on persistence and state alignment tasks in verl and slime, but fall to 19.2\%--36.4\% on rollback tasks with multiple failure exits where agents often omit a recovery branch.
Static analysis takes 0.10~min--0.35~min per task, rejecting 12 invalid edits on GPT-6.2 Astra and 30 on DeepSeek-V4.1-Flash.

\subsection{Hardware-Aware Scheduling}
\label{sec:eval-hw}

\begin{figure}[t]
  \centering
  \includegraphics[width=\linewidth]{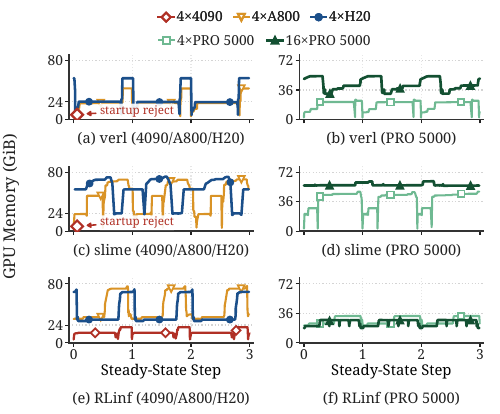}
  \vspace{-0.8em}
  \caption{Per-GPU memory traces of \sys over three steady-state steps for the large models in \autoref{fig:eval-hw-sched}(d)--(f).}
  \label{fig:eval-hw-traces}
  \vspace{-0.5em}
\end{figure}

\textbf{Platforms and workloads.}
We evaluate our capacity guards for \textbf{B1} across four GPU types and multiple cluster sizes without modifying specifications or repeating proof verification.
For the 9B and $\pi_{0.5}$ workloads across 24~GiB--288~GiB of aggregate GPU memory in \autoref{fig:eval-hw-sched}(a)--(c), verl and slime run Qwen3.5-9B with group relative policy optimization (GRPO)~\cite{shao24grpo} on Geometry3K~\cite{lu21geometry3k}, while RLinf runs $\pi_{0.5}$~\cite{black25pi05} with proximal policy optimization (PPO)~\cite{schulman17ppo} on LIBERO~\cite{liu23libero}.
For the large models across 96~GiB--1152~GiB in \autoref{fig:eval-hw-sched}(d)--(f) and \autoref{fig:eval-hw-traces}, verl and slime run Qwen3.5-35B-A3B and RLinf runs OpenVLA-OFT-7B~\cite{kim25openvlaoft} on four GPUs of each type as well as 16~RTX~PRO~5000 GPUs.
Startup probing populates device capacity and sharded footprints so one compiled control plane selects rejection, offloading, or resident execution without manual configuration.

\textbf{Adaptation across device capacities.}
Across 24~GiB--288~GiB of aggregate GPU memory in \autoref{fig:eval-hw-sched}(a)--(c), one frozen specification matches the best static policy on every deployment, avoiding both OOM crashes and unnecessary offloading.
On 1~RTX~4090, \sys rejects oversubscribed 9B runs in under 0.01~ms before model loading, avoiding 35.6~s--50.2~s of native OOM startup, while running $\pi_{0.5}$ with offloading.
On 1~A800 and 1~H20, \sys prevents 9B OOM failures via offloading while keeping $\pi_{0.5}$ resident, reducing RLinf step time over forced offloading by 13.6\% on 1~A800 and 6.5\% on 1~H20.
For verl, step time decreases by 9.6$\times$ from 688.0~s on 1~A800 to 71.3~s on 1~H20 because 80~GiB requires layerwise offloading whereas 96~GiB supports phase offloading, confirming that capacity guards should distinguish offloading modes.
Using four RTX~PRO~5000 GPUs provides 288~GiB of aggregate memory, crossing the resident threshold for 9B models that single GPUs up to 96~GiB cannot satisfy.
At 288~GiB, \sys keeps models resident to match native speed without offloading, reducing step time over offloading by 6.4\% on verl, 2.2\% on slime, and 7.4\% on RLinf.

\textbf{Adaptation for large models.}
On 35B and 7B models across 96~GiB--1152~GiB in \autoref{fig:eval-hw-sched}(d)--(f) and \autoref{fig:eval-hw-traces}, the same capacity guards adapt across both GPU types and cluster sizes.
On four RTX~4090 GPUs, \sys rejects 35B runs in 0.01~ms before model loading, avoiding 142~s--341~s of native OOM startup, while offloading OpenVLA-OFT-7B to complete all 20 steps where native execution without offloading crashes after 37~s.
Across four RTX~PRO~5000, A800, and H20 GPUs, \sys dynamically offloads 35B models to prevent native OOM failures after 106~s--835~s while keeping OpenVLA-OFT-7B resident, reducing RLinf step time over forced offloading by 6.1\%, 20.7\%, and 8.6\%, respectively.
Expanding from 4 to 16~RTX~PRO~5000 GPUs moves all three workloads into resident execution under the same specification, matching native speed without offloading while reducing step time over offloading by 5.1\% on verl, 43.5\% on slime, and 5.4\% on RLinf.
Slime gains the most because Megatron offloading incurs heavy weight transfers between host and GPU memory on the 35B sparse model.
In \autoref{fig:eval-hw-sched}(f), the longer step time of RLinf on 16~RTX~PRO~5000 GPUs than on four GPUs appears identically in native runs due to higher collective communication under a fixed global batch, staying within 0.3\% of native resident latency.

\subsection{Runtime Guards and Scaling Overhead}
\label{sec:eval-runtime}

\begin{figure}[t]
  \centering
  \includegraphics[width=0.95\linewidth]{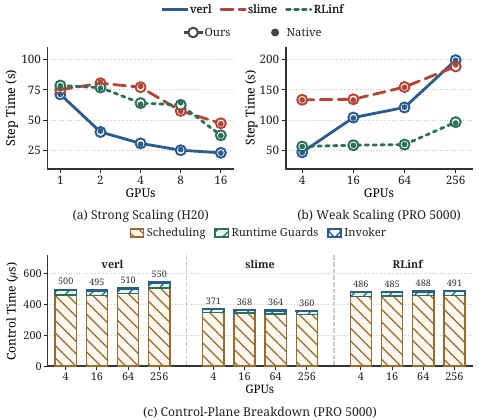}
  \vspace{-0.2em}
  \caption{Scaling overhead on Qwen3.5-9B and $\pi_{0.5}$, showing (a) strong scaling on 1--16~H20 GPUs, (b) weak scaling on 4--256~RTX~PRO~5000 GPUs, and (c) per-step control-plane latency breakdown on RTX~PRO~5000 GPUs.}
  \label{fig:eval-runtime}
  \vspace{-0.5em}
\end{figure}

\textbf{Runtime guards and fault recovery.}
Inline runtime guards and verified rollback handlers eliminate all tested \textbf{B2}--\textbf{B4} violations on live GPU backends with microsecond detection and zero leaked GPU memory.
Across verl, slime, and RLinf, all 9 live checks pass with zero bypassed violations on \textbf{B2} and \textbf{B3} invalid calls, including stale resume steps, unawaited KV cache flushes, conflicting colocated collective flags, and offloading during active rollout, alongside real backend exceptions during checkpoint saving and weight synchronization for \textbf{B4}.
Inline guards reject invalid host calls in 0.5~$\mu$s--15.5~$\mu$s before backend invocation, and \textbf{B4} rollback completes in 0.74~ms on RLinf, 7.10~ms on slime, and 161.7~ms on verl before resuming normal training, with the higher verl latency reflecting asynchronous checkpoint teardown and CUDA offloading to leave zero leaked memory.

\textbf{End-to-end scaling overhead.}
\Sys adds negligible overhead and matches native strong and weak scaling up to 256 GPUs across 16 nodes under identical offload policies and parallelism layouts.
We evaluate strong scaling with a fixed global batch on 1--16~H20 GPUs across two NVLink nodes in \autoref{fig:eval-runtime}(a), where 96~GiB per GPU runs all three workloads from a single device without layerwise offloading.
Across all three systems, \sys tracks native steady-state step times within normal variance, including the temporary increase on slime at 2~H20 GPUs where distributed synchronization overhead is amortized across 4--16 GPUs.
We evaluate weak scaling with a fixed load per GPU on 4--256~RTX~PRO~5000 GPUs across 16 RoCE nodes in \autoref{fig:eval-runtime}(b) to keep device utilization constant at scale.
Step times remain nearly flat within a single node of 16 GPUs and rise across 4--16 nodes due to communication across nodes and rollout tail latency, matching native latency within 0.2\% on verl, 1.4\% on slime, and 1.6\% on RLinf at 256 GPUs.
Control-plane transitions stay off the data-plane critical path, avoiding scaling overhead.

\textbf{Control-plane latency breakdown.}
Per-step instrumentation in \autoref{fig:eval-runtime}(c) confirms that verified scheduling and inline runtime guards remain below 0.001\% of step latency and stay constant from 4 to 256 GPUs.
Across 4--256~RTX~PRO~5000 deployments, total control-plane latency stays within 360~$\mu$s--550~$\mu$s per step, with scheduling taking 336.5~$\mu$s--507.6~$\mu$s, inline guards 19.0~$\mu$s--31.7~$\mu$s, and invoker dispatch 3.9~$\mu$s--10.7~$\mu$s.
Compiled transitions operate on compact workflow states rather than worker handles, so latency depends on specification size rather than cluster scale.

\section{Related Work}
\label{sec:related}

\textbf{RL post-training systems.}
Recent RL systems, including verl~\cite{hybridflow25}, slime~\cite{slime25}, RLinf~\cite{rlinf26}, Weave~\cite{weave26}, DynaRL~\cite{dynarl26}, RollArt~\cite{rollart26}, Seer~\cite{seer26}, and RobustRL~\cite{robustrl26}, optimize throughput and recovery via flexible placement, dynamic scheduling, and asynchronous rollout while leaving coordination in Python training loops, whereas \sys compiles a verified control plane over unmodified backends via typed invokers.

\textbf{Verified control planes and distributed systems.}
IronFleet~\cite{ironfleet15}, Verdi~\cite{verdi15}, Anvil~\cite{anvil24}, and Welder~\cite{welder26} verify safety and liveness of distributed systems and Kubernetes controllers in Dafny, Coq, or Verus~\cite{verus24}, while Kondo~\cite{kondo24} and Basilisk~\cite{basilisk25} automate protocol proofs.
Mace~\cite{mace07}, P~\cite{p13}, and AutoMan~\cite{automan25} compile specifications into executable systems, with AutoMan emitting refinement proofs to keep its generator outside the TCB.
\Sys instead keeps a small dual compiler inside the TCB for direct Python and Lean~4 emission over unmodified GPU backends, adding static pruning, invariant synthesis, and modular proof reuse.

\textbf{Model checking, auditing, and systematic testing.}
Building on Hyperkernel~\cite{hyperkernel17} and Serval~\cite{serval19}, \sys proves unbounded workflows over symbolic capacities in Lean~4 rather than relying on bounded checking or SMT.
TrainVerify~\cite{trainverify25} verifies data-plane tensor equivalence, Specula~\cite{specula26} extracts TLA+ models with automated trace conformance checking to eliminate gaps between models and code under bounded checking, and VeriPy~\cite{veripy26} checks Python components with Lean axiom auditing and runtime guards.
We extend mechanical auditing and runtime guards to RL coordination across workers with version bounds and proof reuse.
Systematic testing, including Sieve~\cite{sieve22}, Acto~\cite{acto23}, Kamera~\cite{kamera26}, FoundationDB~\cite{fdb21}, Plumbline~\cite{plumbline26}, and Mallory~\cite{mallory23}, explores perturbed schedules or concrete runs, whereas \sys proves invariants over all reachable states.

\section{Conclusion}
\label{sec:conclusion}

We presented a framework compiling one declarative specification into an executable Python control plane and a Lean~4 formal model.
Static error detection, boundary invariant synthesis, and modular decomposition scale verification across symbolic capacities, while incremental proof reuse and mechanical auditing in Lean~4 sustain guarantees as RL systems evolve.
Across verl, slime, and RLinf, \sys verifies 149 workflows covering 88.4\%--92.9\% of bug issues and 92.5\%--96.1\% of fix PRs, uncovers 103 unreported defects with all 38 RLinf bugs confirmed upstream, and enforces hardware-aware scheduling and runtime guards on unmodified backends with negligible overhead up to 256 GPUs.

\bibliographystyle{plain}
\bibliography{references}

\end{document}